\RequirePackage{xcolor}
\documentclass[aps,prb,twocolumn,showpacs,superscriptaddress,groupedaddress]{revtex4-2}
\usepackage{graphicx}
\usepackage[english]{babel}
\usepackage{hyperref}
\definecolor{link}{rgb}{0.1,0.1,0.9}
\hypersetup{colorlinks=true,linkcolor=link,citecolor=link,urlcolor=link,linktocpage}
\usepackage{epstopdf}
\usepackage{amsmath}
\usepackage{amssymb}
\usepackage{longtable}
\usepackage{mathtools}
\usepackage{float}
\usepackage{subfigure}
\usepackage{booktabs}
\usepackage{adjustbox}
\usepackage{multirow}
\usepackage{dcolumn}
\usepackage[normalem]{ulem}

\setcitestyle{numbers,square}

\setcitestyle{numbers,square}

\begin{document}

\title{Defect-Driven Electronic and Magnetic Reconstruction in $\mathrm{Cr_2Si_2Te_6}$}


\author{Sandeep Soni$^1$, Abhishek Ghosh$^2$$^,$$^1$, Subhrajyoti Koley$^1$, Harish Chandr Chauhan$^1$, and Pintu Das$^{*1}$}

\affiliation{$^1$Department of Physics, Indian Institute of 
Technology Delhi, Hauz Khas, New Delhi 110016, India}
\altaffiliation[Corresponding author: ]{pintu@physics.iitd.ac.in}

\affiliation{$^2$Institute of Solid State Physics, 
Technische Universit\"at Wien, Vienna, Austria}

\begin{abstract}
While defect engineering tunes spin states and charge transport in 2D van der Waals magnetic semiconductors, the atomic-scale mechanisms linking local lattice perturbations to macroscale properties remain unclear. In this work, we show that post-annealing can modulate the electronic and magnetic properties of a van der Waals magnet while preserving its crystal symmetry. Magnetization and transport investigations of $\mathrm{Cr_2Si_2Te_6}$ (CST) indicate that post-annealing enhances the Curie temperature ($T_{\mathrm{C}}$), strengthens the uniaxial magnetocrystalline anisotropy, and significantly lowers the electrical resistance ($\sim 10^8\,$ times at $6$ K), with the transport activation energy decreasing from $\sim 189.3$ meV to  $\sim 10.7$ meV. Concurrently, the low-field magnetoresistance evolves from a featureless plateau to a hysteretic, butterfly-shaped response that aligns with magnetization reversal in post-annealed CST. Atomic-resolution scanning tunneling microscopy reveals that post-annealing generates a Te-vacancy-dominated defect landscape $\left(\approx 7 \times 10^{12}\,\text{cm}^{-2}, or\ \approx 0.9\%\right)$ of the surface Te sites, accompanied by much sparser Si- and Cr-related defects. Together, these defects create a finite density of localized electronic states at the Fermi level ($E_{\rm{F}}$), which drives 2D Mott variable-range hopping in post-annealed CST. First-principles calculations show that $\mathrm{Te}$-poor conditions promote $\mathrm{Te}$ vacancies that trap interstitial $\mathrm{Cr}$ ($-0.90\,\text{eV}$), effectively modulating the electronic and magnetic properties of post-annealed CST. Our investigations thus demonstrate that post-annealing provides an effective route to tailor the electronic and magnetic properties of 2D magnets, enabling potential spintronic applications.
\begin{description}
\item[Keywords]
van der Waals ferromagnet, self-flux growth, $\mathrm{Cr_2Si_2Te_6}$, defect engineering, STM, magnetic anisotropy, magnetotransport, DFT.

\end{description}
\end{abstract}
\maketitle

\section{Introduction}

Ferromagnetic (FM) semiconductors with interlayer van der Waals (vdW) interaction have emerged as a new platform for exploring quantum phenomena and next-generation spintronic architectures in low-dimensional systems ~\cite{gong2017discovery,huang2017layer,burch2018magnetism,gibertini2019magnetic}. A hierarchy of different energy scales governs their physics. In an isotropic 2D Heisenberg magnet, excitation of spin waves destroys long-range order at any finite temperature ~\cite{mermin1966absence}; a uniaxial anisotropy $K$ opens a spin-wave gap and stabilizes magnetic order at a temperature that depends logarithmically on the ratio of exchange to anisotropy, $T_{\rm{C}}$ $\propto \frac{J}{\ln(\pi^{2} J / K)}$ ~\cite{bander1988ferromagnetism,lado2017origin}. In $\mathrm{Cr}$-based vdW magnets $\mathrm{Cr_2X_2Te_6}$ ($\mathrm{X} = \mathrm{Sn}, \mathrm{Ge}, \mathrm{Si}$), this anisotropy originates largely from the spin–orbit coupling of the heavy ligands, transferred to the magnetic ions through metal–ligand covalency~\cite{lado2017origin}. The local ligand environment of each $\mathrm{Cr}$ ion therefore matters directly for the macroscopic ordering temperature. The atomically sharp, dangling-bond-free top surfaces of vdW magnets enable fabrication of artificial vertical heterostructures that facilitate pure spin transport and exotic proximity-induced states ~\cite{geim2013van,choi2022emergent,zollner2018electrically,karpiak2020magnetic}, while their weak long-range order can be tuned by electric fields, strain, and chemistry ~\cite{wang2018electric,jiang2018controlling, o2023enhanced}. The low-temperature investigations of these vdW materials provide a fundamental gateway for mapping and designing ultra-low-power devices, which can eventually be scaled to room temperature for spintronic applications~\cite{wang2022magnetic, kajale2024two, zhang2022above}. Among $\mathrm{Cr_2X_2Te_6}$ (X = Sn, Ge, Si)~\cite{carteaux1991magnetic, carteaux1995crystallographic, siberchicot1996band, zhuang2015computational, shen2019first}, $\mathrm{Cr_2Si_2Te_6}$ (CST), a correlated Mott insulator, has drawn significant attention due to its intrinsic ferromagnetic character, semiconducting transport, and strong magnetocrystalline anisotropy~\cite{carteaux19952d,lin2016ultrathin}.

CST has a Curie temperature ($T_\mathrm{C}$) of $\sim33$\,K, an out-of-plane easy axis, and 2D Ising-like spin correlations~\cite{liu2016critical}. It displays an indirect and direct band gap of $\mathrm{0.4}$ and $\mathrm{1.2}$ eV, respectively~\cite{casto2015strong}. The underlying physics of CST is governed by a delicate competition between localized $d$-electron correlations and hybridization, where the long-range FM order is stabilized via the competing superexchange pathways between Cr ($3d$) and Te ($5p$) orbitals ~\cite{zhang2019unveiling}. The weak interlayer vdW bonding and chemically stable lattice of CST enable the exfoliation of the material down to a few-layer limit while preserving its long-range magnetic order~\cite{yuan2026gate,fujita2022x}. The magnetic interactions, anisotropy, and electronic properties of CST can be simultaneously modulated by various external stimuli—including chemical doping, intercalation, electrostatic gating, strain, and proximity coupling~\cite{li2021magnetic, lin2016ultrathin, kang2023field, pan2023pressure, zollner2018electrically}—making CST an ideal platform for studying low-dimensional magnetism and spintronic physics.

 Despite extensive reports on modified global properties of the material with these macroscopic strategies, the role of native point defects at the atomic scale, which provides a more fundamental understanding of the properties, remains largely unexplored. Native point defects, such as isolated vacancies, antisites, and interstitials, provide an atomic-scale pathway for modulating the local coordination environment and can substantially modify the orbital hybridization, electronic structure, and magnetic interactions in 2D vdW magnets~\cite{pizzochero2020atomic,cheng2018robust,hao2018atomic}. In CST, where the magnetic exchange interactions are closely linked to Cr-Te orbital hybridization, even a subtle perturbation in the local atomic environment can significantly affect its physical properties~\cite{liu2022short, li2023abnormal} In this context, post-growth thermal annealing has emerged as a premier strategy to engineer the sub-nanometer intrinsic defect landscape of low-dimensional materials by promoting the formation, migration, and spatial redistribution of vacancies and interstitials, thereby enabling a controlled modulation of magnetic and electronic properties of the host material without altering the global stoichiometry~\cite{forrest2016effects}. $\mathrm{Te}$ is the most volatile constituent of chromium tellurides; therefore, $\mathrm{Te}$ defects (vacancies or interstitials) may play a crucial role in the modified magnetism and magnetotransport behavior observed in thermally treated layered tellurides~\cite{lee2024controlling,wang2022effect, guillet2024magnetic,tran2026annealing}.
 
In a correlated Mott insulator like CST~\cite{zhang2019unveiling}, however, it remains unclear which defects form upon annealing, whether they are thermodynamically or kinetically selected, and how they influence exchange interactions, magnetic anisotropy, and electronic transport. Changes in the magnetism and conductivity of doped CST have frequently been rationalized using a rigid-band carrier doping or $\mathrm{Cr}^{3+}/\mathrm{Cr}^{2+}$ mixed-valence picture~\cite{liu2021enhancement}. However, these interpretations have not been tested against clearly identified, atomically resolved defect structures. Point defects are expected to affect CST in two distinct ways. First, a missing $\mathrm{Te}$ ligand can alter $\mathrm{Cr–Te}$ covalency and, consequently, the magnetic anisotropy, which directly governs $T_{\mathrm{C}}$. Second, defect-derived states within the band gap can provide a conduction channel whose efficiency depends exponentially on defect spacing~\cite{shklovskii1984electronic}. Thus, a single defect species may simultaneously control both magnetism and transport, requiring an investigation of the material's properties at both the global and local scales.

In this work, we present a detailed analysis of the structural, magnetic, and magnetotransport properties of as-grown and post-annealed CST single crystals. Post-annealing increases the uniaxial magnetic anisotropy by $\approx 50\%$, quantitatively accounting for the observed enhancement in $T_{\mathrm{C}}$. Simultaneously, the transport activation energy drops by nearly an order of magnitude as the conduction mechanism shifts from intrinsic band transport to defect-mediated hopping, rendering magnetoresistance a sensitive probe of magnetic domain reversal. Using atomic-resolution scanning tunneling microscopy (STM) supported by first-principles density functional theory (DFT) calculations, we correlate these bulk phenomena with atomic-scale defect structures. We find that annealing preserves the overall crystal structure while generating a Te-vacancy-dominated defect landscape alongside sparse cation-related defects. Our DFT calculations reveal that a Te-deficient environment energetically favors Cr redistribution. Rather than inducing rigid-band doping, these defects open low-energy conduction channels via defect-specific orbital reconstruction and enhance the magnetocrystalline anisotropy by modifying $\mathrm{Cr}\,d{-}\mathrm{Te}\,p$ hybridization. Because these modifications arise from point defects within otherwise intact van der Waals (vdW) layers, thermal defect engineering offers a scalable, symmetry-preserving route to tailor exfoliable magnetic semiconductors for nanoscale spintronic devices.

\begin{figure*}
  \centering
  \includegraphics[width=0.9\linewidth]{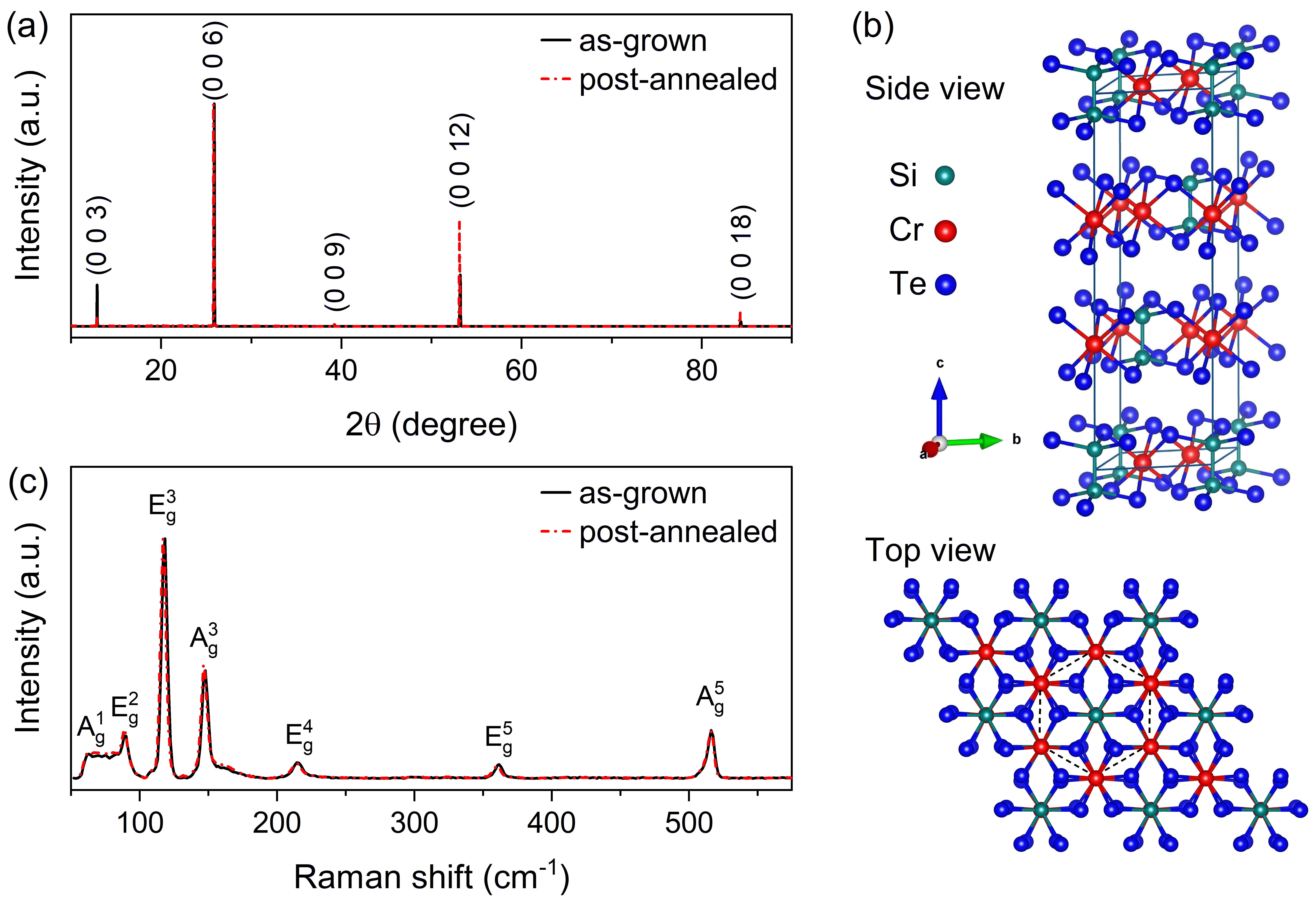}
\caption{Structural and qualitative analyses of the as-grown and post post-annealed samples.  (a) Side and top view of the crystal structure of CST (space group: $R\bar{3}$), highlighting the layered crystal structure and vdW gaps (b) Indexed XRD pattern of as-grown and post-annealed CST recorded using the exfoliated top surface. (d) Raman spectrum on freshly exfoliated as-grown and post-annealed CST crystals.}
  \label{Physical_characterizations}
\end{figure*}

\section{Results and Discussion}

\subsection{Crystal structure and phase purity}

Single crystals of CST were grown using the self-flux method; see the experimental details given below. The X-ray diffraction (XRD) measurements ($\theta\text{--}2\theta$ scans) of the synthesized CST crystals [Fig.~\ref{Physical_characterizations}(a)] exhibit exclusively sharp, high-intensity periodic reflections. The peaks are indexed as ($0\,0\,l$) ($l=3n$, $n=1, 2, 3, \dots, N$, where $N \in \mathbb{Z}^+$), confirming long-range crystalline orientation and unperturbed vdW stacking along the $c$-axis. Rietveld refinement of the powder XRD data~\cite{SM} further confirms the phase purity of both the as-grown and post-annealed CST crystals. Our analysis reveals a well-defined rhombohedral crystal structure (space group $R\overline{3}$, No.~148) [Fig.~\ref{Physical_characterizations}(b)] with refined lattice parameters of $a = b = 6.756(3)\,\text{\AA}$ and $c = 20.643(2)\,\text{\AA}$ for as-grown CST, and $a = b = 6.752(3)\,\text{\AA}$ and $c = 20.612(2)\,\text{\AA}$ for post-annealed CST, consistent with the previous reports~\cite{casto2015strong,achinuq2022covalent}. Spatially averaged EDX spectra indicate a homogeneous elemental distribution and show excellent agreement with the expected stoichiometry of the ideal crystal composition. To further evaluate the crystalline quality, Raman spectroscopy measurements [Fig.~\ref{Physical_characterizations}(c)] were performed on freshly exfoliated bulk crystals of both the as-grown and post-annealed CST. We observe all seven reported Raman-active modes for both sets of samples, located at $66.39\,\mathrm{cm}^{-1}$, $88.74\,\mathrm{cm}^{-1}$, $118.01\,\mathrm{cm}^{-1}$, $147.56\,\mathrm{cm}^{-1}$, $215.11\,\mathrm{cm}^{-1}$, $361.44\,\mathrm{cm}^{-1}$, and $516.11\,\mathrm{cm}^{-1}$, which are assigned to the $A_g^{1}$, $E_g^{2}$, $E_g^{3}$, $A_g^{3}$, $E_g^{4}$, $E_g^{5}$, and $A_g^{5}$ phonon modes, respectively~\cite{milosavljevic2018evidence}. The well-resolved, sharp, and intense peaks across the measured spectral range provide strong spectroscopic evidence of high crystalline quality. Furthermore, the narrow full-width at half maximum (FWHM) of the Raman modes indicates a highly uniform strain distribution throughout the samples~\cite{richter1981one}.

The structural and compositional characterizations discussed above show no appreciable difference between the macroscopic properties of the as-grown and post-annealed CST. Therefore, to identify any potential effects of post-annealing, we next perform a magnetization investigation.

\subsection{Enhanced ferromagnetic order and uniaxial anisotropy}

\begin{figure*}[htb]
  \centering
  \includegraphics[width=0.9\linewidth]{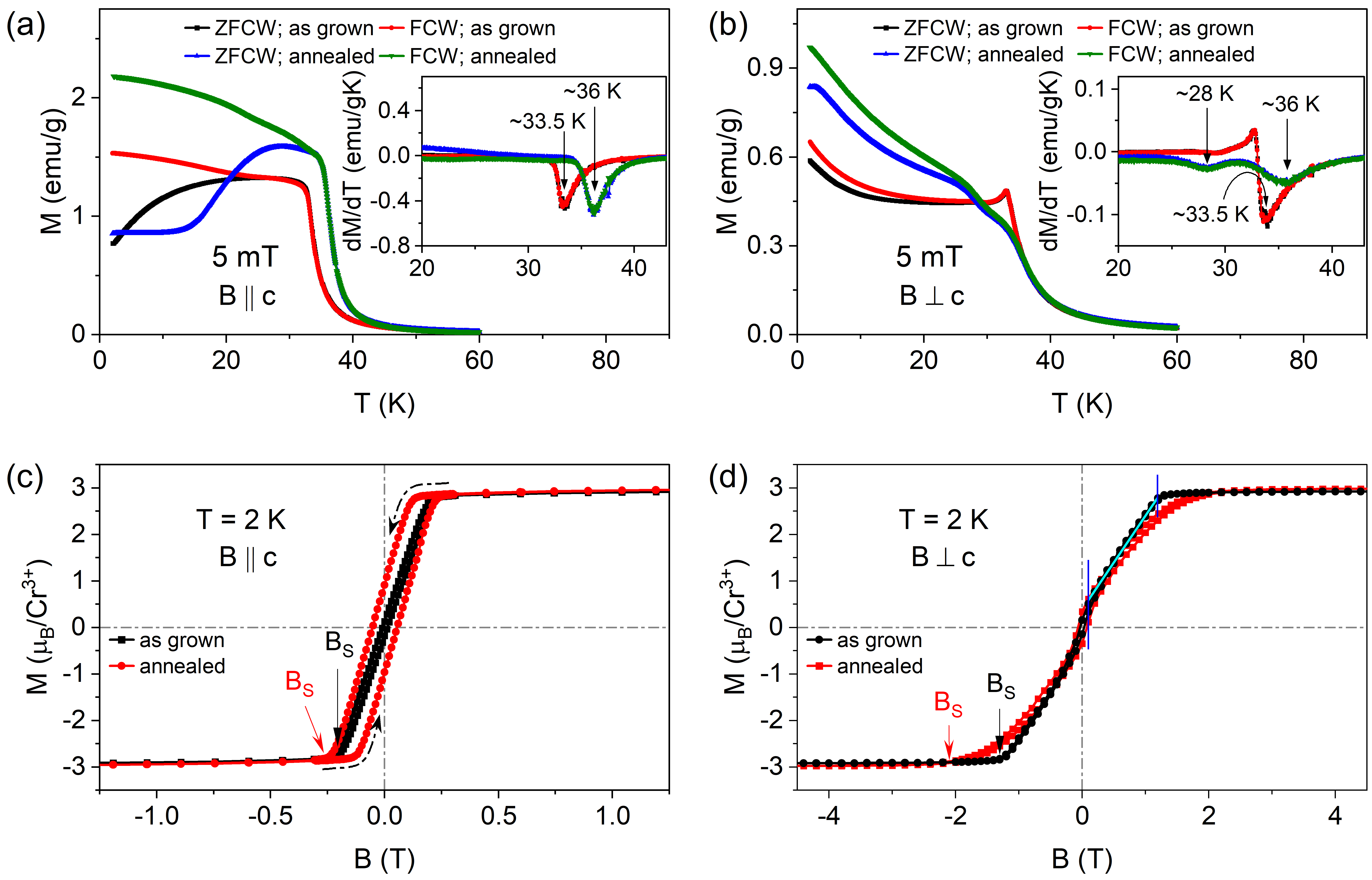}
  \caption{Magnetic properties of as-grown and post-annealed CST. Temperature dependence of magnetization (M-T) recorded in ZFC and FC warming modes at a magnetic field of $B=5$ mT for (a) $B \parallel c$ and (b) $B \perp c$. The insets in the respective figures show $\frac{dM}{dT}$, which yields $T_\mathrm{C} = 33.5\text{ K}$ for the as-grown and $T_\mathrm{C} = 36.0\text{ K}$ for the post-annealed CST crystals. The $\mathrm{B}$ dependence of magnetization recorded at $\mathrm{2\ K}$ for (c) $B \parallel c$ and (d) $B \perp c$.}
  \label{MH_MT_all}
\end{figure*}

Bulk CST exhibits a ferromagnetic ground state with the magnetic easy axis along the crystal's c-axis. The magnetic order is stabilized by the competition between the dominating intralayer ferromagnetic superexchange between the neighboring $\mathrm{Cr}^{3+}$ ions mediated by Te ligands through a nearly $90^{\circ}$ $\mathrm{Cr–Te–Cr}$ exchange path and a weak intralayer antiferromagnetic exchange governed by the direct coupling between $\mathrm{Cr}^{3+}$ ions across the vdW gap~\cite{zhu2021topological,williams2015magnetic, zhang2019unveiling,mandal2026detection}. Given the sensitivity of these magnetic exchange interactions to the local coordination environment, we investigate the effect of post-annealing on the magnetic properties of the sample through bulk magnetization measurements. Figures \ref{MH_MT_all}(a) and \ref{MH_MT_all} (b) show the zero-field-cooled (ZFC) and field-cooled (FC) M-T curves measured at $B=\rm{5}$ mT for $B\parallel c$ and $B\perp c$, respectively. From the minimum of $\frac{\mathrm{dM}}{\mathrm{d}T}$, we obtain $T_\mathrm{C} = 33.5\text{ K}$ for as-grown and $T_\mathrm{C} = 36.0\text{ K}$ for post-annealed CST~\cite{carteaux19952d,williams2015magnetic}. We thus find the first evidence of the effect of post-annealing. The ZFC–FC bifurcation temperature, below which anisotropy dominates over thermal energy, rises from $26$ to $34$ K for $B\parallel c$ and from $32.0$ to $34.5$ K for $B\perp c$, respectively, for as-grown and post-annealed CST. This bifurcation shift persists at higher $B$ values: at $B=50$ mT, the bifurcation occurs at $\approx17$ K (as-grown) and $\approx29$ K (annealed), and at $100–150$ mT at $\approx12$ and $\approx23$ K, respectively. The divergence between the ZFC and FC M-T curves for the as-grown CST [Fig.~\ref{MH_MT_all}(a)] indicates the presence of intralayer antiferromagnetic coupling between $\mathrm{Cr-Cr}$ ions, which weakens with increasing temperature due to lattice expansion. Both the antiferromagnetic coupling and the ferromagnetic character are enhanced in the post-annealed sample as indicated by the changes in its M-T curves, see Figs. \ref{MH_MT_all}(a) and \ref{MH_MT_all}(b). This is possibly due to lattice contraction upon post-annealing.

The ZFC and FC irreversibility temperature decreases with field, as expected for thermally activated domain-wall depinning, and its systematic upward shift after annealing [see Figs. \ref{MH_MT_all}(a) and \ref{MH_MT_all} (b)] indicates stronger pinning and anisotropy barriers~\cite{shabunina2022magnetic, joy1998relationship}. Curie–Weiss fits to $\chi^{-1}(T)$ measured at $B=5$ T between $150$ and $300$ K (Table \ref{Tab:Magnetization_properties}) yield effective moments of $3.72–3.92 \mu_{\mathrm{B}}/\rm{Cr}$, consistent with the spin-only value of $3.87 \mu_{\mathrm{B}}/\mathrm{Cr^{3+}}$ for $\mathrm{Cr}^{3+}$ (the total spin quantum number, S = 3/2). The positive Weiss temperature $\theta _{\mathrm{CW}}$ increases from $56.5$ to $70$ K ($B\parallel c$) and from $61$ to $67$ K ($B\perp c$) upon annealing. Notably, the obtained $\theta _{\mathrm{CW}}$ values are nearly double the $T_{\mathrm{C}}$~\cite{liu2019anisotropic,casto2015strong}, indicating a strengthening of the net ferromagnetic exchange, since the exchange interaction $J\propto T_{\rm{C}}$. The post-annealed CST shows an additional dip near $\mathrm{28\ K}$ when $B\perp c$. A similar feature has already been reported for CST below $T_{\mathrm{C}}$, although the microscopic origin remains unclear~\cite{liu2022short}. This feature seems to be attributed to the modulation of magnetic exchange coupling, magnetic anisotropy, and domain reconfiguration. Figures \ref{MH_MT_all}(c) and \ref{MH_MT_all}(d) show the field-dependent magnetization (M-H) isotherms recorded at $\mathrm{2\ K}$ for both the as-grown and post-annealed samples by applying $B \parallel c$ and $B \perp c$, respectively. The enhanced magnetic hysteresis, coercive field, and remanence of the post-annealed crystal [Fig. \ref{MH_MT_all}(c)] suggest an enhanced energy barrier for magnetization reversal, potentially arising from the modified magnetic anisotropy and domain-wall dynamics ~\cite{krishnan1999magnetism,givord2003physics}. The M-H at $2\, \rm{K}$ shows saturation magnetization value of $\sim 3\,\mu_B/\rm{Cr}$ within the experimental error limit in both the as-grown and post-annealed samples, which is expected for $\rm{Cr^{3+}}$ ($M_S=gS\mu_B$, where $g=2$ is the Lande $g$-factor).

\begin{table*}[htbp]
\centering
\caption{Curie-Weiss temperature ($\theta_{CW}$) and effective magnetic moment ($\mu_{\text{eff}}$) extracted from the linear fits to $\chi^{-1}(T)$ between $150$ and $300\,\rm{K}$, and demagnetization field ($B_d$), anisotropy field ($B_K$), uniaxial anisotropy energy ($K_u$) calculated for the samples.}
\begingroup
\renewcommand{\arraystretch}{1.5} 
\begin{tabular}{lllcllclll}
\hline
\hline
\multirow[t]{10}{*}{Sample} & {Field orientation} & $\mathrm{\theta_{CW}}$ & {$\mu_{\text{eff}}$} & {$B_S$} & {$N$} & {$B_d$ ($\mu_0NM_S$)} & {$B_K$} & {$K_{u}$} & {$K_{u}/n_{\rm{Cr}}$} \\

{} & {} & (K) & ($\mu_{\mathrm{B}}/\mathrm{Cr}$) & {T} & {} & {T} & {T} & {$J\, m^{-3}$} & {$\rm{meV}/\rm{Cr}$} \\
\hline
{As-grown} & $H \parallel \mathrm{c}$ & 56.5 & 3.92 & {$\approx0.20$} & {$N_c\approx0.784$} & {$\approx0.20$} & {} & {} & {} \\

{} & $H \perp \mathrm{c}$   & 61 & 3.72 & {$\approx1.30$} & {$N_{ab}\approx0.00$} & {0.000} & {$\approx1.56$} & {$\approx1.60\times10^5$} & {$\approx0.135$} \\
{Post-annealed} & $H \parallel \mathrm{c}$ & 70 & 3.87 & {$\approx0.25$} & {$N_c\approx0.784$} & {$\approx0.203$} & {} & {} & {} \\

{} & $H \perp \mathrm{c}$ & 67  & 3.80 & {$\approx2.10$} & {$N_{ab}\approx0.00$} & {0.000} & {$\approx2.36$} & {$\approx2.42\times10^5$} & {$\approx0.205$} \\
\hline
\hline
\end{tabular}
\endgroup
\label{Tab:Magnetization_properties}
\end{table*}

For $B \parallel c$, the internal field remains close to zero in CST ($\mu_0H_{int}=B_{ext}-NM$) while domains are swept out. This occurs because the demagnetization factor, $N$, is expected to be close to $1$~\cite{PhysRevApplied.10.014030}. Consequently, saturation requires $B$ to be equal to the demagnetizing field, $B_d$. Approximating the CST crystal as a thin-plate system with large planar dimensions yields a c-axis demagnetizing factor of $N_c \approx 1$ and $N_{ab} \approx 0$ (in SI units)~\cite{PhysRevApplied.10.014030}. Numerical estimations thus indicate $B_d = B_S= \mu_0N_cM_S \approx 0.26$ T, or $3.0\, \mu_B/\rm{Cr^{3+}}$~\cite{SM}, where $M_S=\mathrm{n_{Cr}m_{Cr}}\mu_B$ (Table \ref{Tab:Magnetization_properties}), where $n_{\rm{Cr}}$ and $m_{\rm{Cr}}$ represent the number of $\rm{Cr}$ atoms per unit volume and magnetic moment of $\rm{Cr^{3+}}$ ion, respectively. The as-grown sample saturates at $B_S\approx0.20$ T, corresponding to $B_d$ for a reduced $N_c \approx 0.784$. This reduction stems from the finite planar dimensions of the as-grown CST crystal. In contrast, the post-annealed sample saturates at a higher field of $\approx0.25$ T. Because the physical dimensions of the post-annealed crystal remain nearly identical to those of the as-grown sample, this elevated saturation field indicates the emergence of moderate magneto-crystalline anisotropy rather than a change in shape. Consequently, the highly uniform magnetic behavior of the as-grown sample—dictated by its thin-plate geometry—is modulated upon annealing due to structural or chemical modifications, likely arising from annealing-induced vacancy defects and associated dangling bonds. Easy-axis saturation can therefore be understood as primarily shape-limited in the as-grown state, with a moderate anisotropy-driven contribution developing in the post-annealed CST.

The hard-axis ($B \perp c$) $B_S$ increases from $\approx1.3$ to $\approx2.1$ T upon annealing. Assuming an ideal thin-plate limit ($N_c \approx 1$), the uniaxial anisotropy constant calculated via $K_u \approx M_S(B_S^{\perp} + \mu_0M_S)/2$ yields $K_u \approx 1.6 \times 10^5$ $\rm{J\,m^{-3}}$ for the as-grown sample and $K_u \approx 2.4 \times 10^5$ $\rm{J\,m^{-3}}$ after annealing$-$representing an increase of $\approx50\,\%$~\textbf{(Refs)}. Per $\rm{Cr}$ ion, this corresponds to a rise in the anisotropy energy from $\approx0.13$ to $\approx0.21$ meV, and a shift in the anisotropy field, $B_K = 2K_u/M_S$, from $\approx1.6$ to $\approx2.4$ T~\cite{SM}. Notably, varying $N_{c}$ from $1.0$ to $0.7$ minimally impacts these computed values of $B_K$ and $K_u$, see Table \ref{Tab:Magnetization_properties} in the SM. Annealing therefore strengthens the out-of-plane uniaxial anisotropy alongside $T_{\rm{C}}$ and $\theta_{CW}$. This enhancement in anisotropy alone can quantitatively account for the observed rise in $T_{\rm{C}}$. In a quasi-2D Heisenberg ferromagnet, the anisotropy gap $\Delta \propto K$ suppresses the infrared divergence of thermal spin waves, establishing an ordering temperature that follows $T_{\rm{C}} \approx 4\pi JS^2/ln(\pi^2J/\Delta)$~\cite{bander1988ferromagnetism,lado2017origin}.

At fixed exchange, $T_{\rm{C}}^{PA}/T_{\rm{C}} = L/(L-ln(K_u^{PA}/K_u))$ with $L=ln(\pi^2J/K_u)$, where $PA$ stands for post-annealing~\cite{bander1988ferromagnetism}. Here, estimating the nearest-neighbor exchange from the as-grown $\theta_{CW}$ in the mean-field honeycomb limit, $k_B\theta_{CW}=zJS(S + 1)/3$ with $z = 3$ and $S = 3/2$, gives $J \approx 15$ K ($\approx1.3$ meV). Together with $K_u \approx 0.135$ meV per $\rm{Cr}$, this yields $L \approx 4.55$~\cite{SM}. The measured anisotropy ratio $K_u^{PA}/K_u \approx 1.52$ results $K_u^{PA}~0.21$ meV and predicts $T_{\rm{C}}^{PA}/T_{\rm{C}} \approx 1.08–1.14$ for $L = 4.6–6$, compared with the measured $36.0/33.5 = 1.075$. The enhancement of $T_{\rm{C}}$ is therefore consistent with being anisotropy-driven, a hallmark of low-dimensional magnetism, rather than requiring a large change in the exchange itself. Microscopically, the ferromagnetic superexchange and anisotropy of $\rm{Cr}$-tellurides are sensitive to Cr $d$–Te $p$ orbital hybridization and spin-orbit coupling of the $\rm{Te}$ ligand ~\cite{achinuq2022covalent,zhang2019unveiling,kim2019giant}. Given the strong spin–lattice coupling in CST ~\cite{casto2015strong} together with experimental evidence of thermally induced atomic rearrangements in related $\rm{Cr}$-tellurides ~\cite{hatayama2019cr,lasek2022van}, post-annealing can perturb the local $\mathrm{Cr–Te}$ coordination environment, thereby modifying both magnetic exchange interactions and magneto-crystalline anisotropy. The concurrent increase in $\theta_{\mathrm{CW}}/T_{\rm{C}}$ from 1.69 to 1.94 for ($B \parallel c$) suggests modified magnetic correlations and long-range ordering in the sample. Furthermore, local structural imperfections may introduce additional energy barriers to domain-wall motion, which contribute to the observed magnetic hysteresis and additional temperature-dependent phase transitions [Figs. \ref{MH_MT_all}(a) and \ref{MH_MT_all}(b)] in post-annealed CST. These pronounced magnetic modifications motivated us to investigate the effect of annealing on the charge-conduction mechanisms in CST.

\begin{figure*}
\centering
\includegraphics[width=0.9\linewidth]{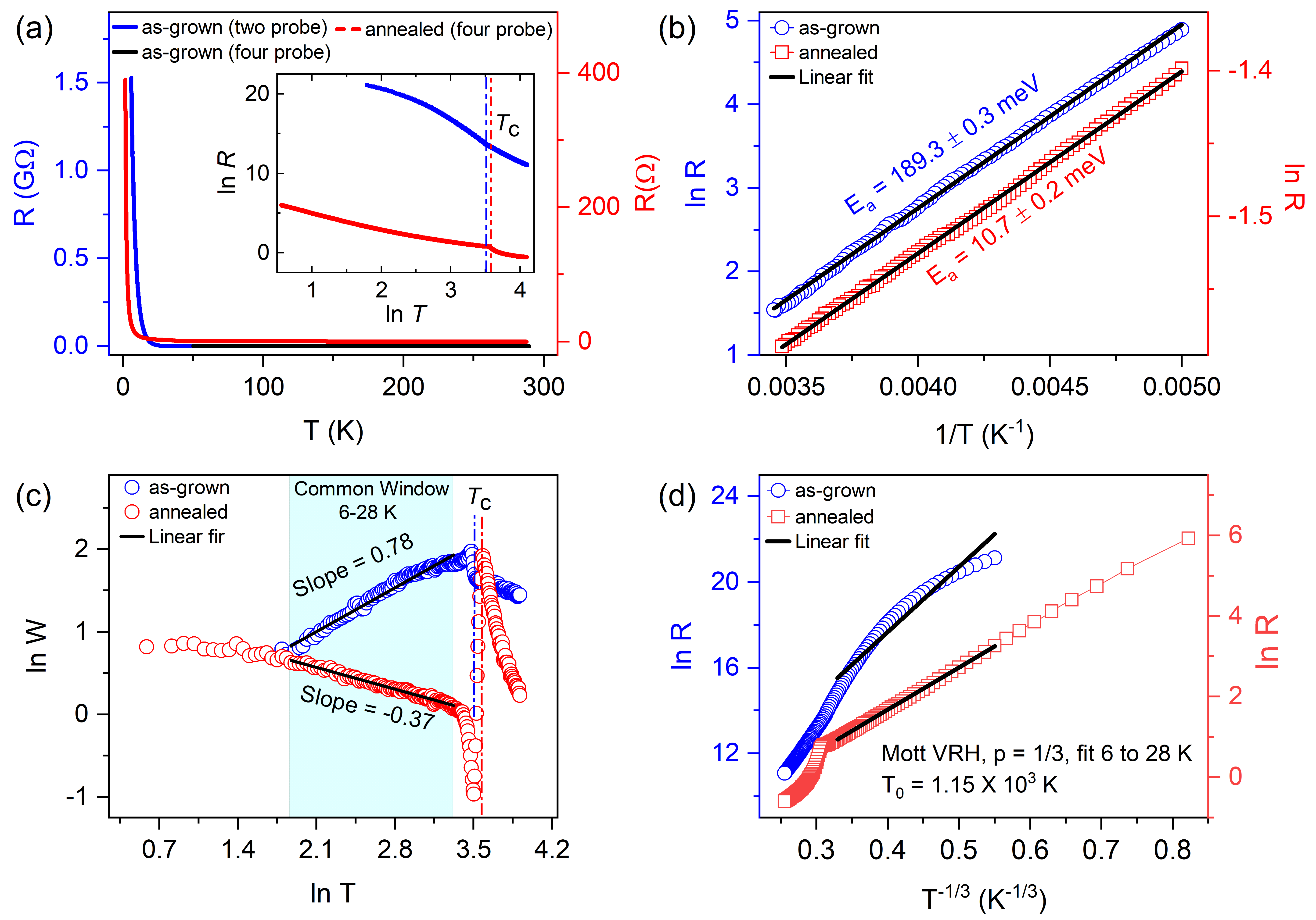}
\caption{Electrical characterization of the bulk crystals. (a) resistance vs. temperature measurement for both (as-grown and
post-annealed) samples. The significant reduction in resistance in the post-annealed sample enables conventional four-probe transport measurements down to $1.8$ K. The inset of Figure 3 (a) shows the Arrhenius fit of ln(R) vs. 1/T for activation energy calculation. Figure 3 (b) shows a log plot of resistance vs. T (the inset shows the derivative of log R vs. T).}
\label{ET}
\end{figure*}

\subsection{Weakening of semiconducting behavior: Emerging 2D Mott variable range hopping}

The temperature-dependent resistance (R-T) of both as-grown and post-annealed samples [Fig. \ref{ET}(a)] exhibits semiconducting behavior over the entire measured temperature range. The post-annealed sample shows a dramatic decrease in the electrical resistance by two orders of magnitude ($\approx4.3~\Omega$ to $\approx0.2~\Omega$) at $300~\mathrm{K}$ and nearly eight orders of magnitude at $6~\mathrm{K}$ ($\sim 1.5~\mathrm{G}\Omega$ to $\approx20~\Omega$). The drastic reduction in resistance following annealing demonstrates the tunability of charge conduction in the correlated Mott insulator CST ~\cite{zhang2019unveiling}, potentially arising from thermally induced rearrangements that modify orbital hybridization and carrier localization. This observation is consistent with the sensitivity of correlation-driven insulating states to perturbations of the local structural and electronic environment~\cite{jin2025correlation, liu2022short}, highlighting the potential of post-growth annealing as an effective route to tailoring charge transport in Mott-type vdW magnets.

The R-T curve plotted on a logarithmic scale ($\ln(R)$ vs. $\ln(T)$) reveals a pronounced anomaly in the post-annealed CST at around 36\, K [inset of Fig.~\ref{ET}(a)]. This feature is in excellent agreement with the $T_{\mathrm{C}}$ obtained independently from the M-T measurements [Figs.~\ref{MH_MT_all}(a) and \ref{MH_MT_all}(b)], indicating a clear correlation between electronic transport and magnetic ordering in the material. Unlike its post-annealed counterpart, the $\ln(R)-\ln(T)$ curve of the as-grown CST (inset of Fig. \ref{ET}(a)) exhibits only a subtle anomaly near 33 K~\cite{SM}. This is attributed to the remarkably high background resistance ($\sim M\Omega$), which effectively suppresses the relative contribution of the magnetic scattering component~\cite{weiss1959spin,matsukura1998transport}. The observed subtle slope change aligns well with the $T_{\mathrm{C}}$ independently determined from bulk magnetization measurements, confirming an underlying spin-charge coupling in the as-grown sample as well, despite the highly insulating background.

We investigated the high-temperature R-T data using the Arrhenius relation~\cite{li2022coexistence},
\begin{equation}
    R\propto \displaystyle e^{\frac{E_a}{k_BT}}
    \label{Arrhenius_relation}
\end{equation}
to gain insight into the charge-transport and thermal activation mechanisms in the as-grown and post-annealed samples. Arrhenius fits (Eq. \ref{Arrhenius_relation}) of $\ln(R)$ vs $T^{-1}$ in the high-temperature regime [Fig. \ref{ET}(b)] yield activation energies ($E_{\mathrm{a}}$) of $189.3\pm 0.3~\mathrm{meV}$ and $10.7\pm 0.2~\mathrm{meV}$, respectively, for the as-grown and post-annealed samples~\cite{li2022coexistence}. A second set of samples yields $E_{\mathrm{a}}$ values of $168.5\pm 0.2~\mathrm{meV}$ and $8.5\pm 0.03~\mathrm{meV}$ for the as-grown and post-annealed samples, respectively~\cite{SM}, replicating the resistance anomalies at $T_{\mathrm{C}}$. This drastic reduction in $E_{\mathrm{a}}$ is thus robust against sample-to-sample variations. For the as-grown crystal, $E_{\mathrm{a}}$ is close to half of the indirect gap of $\sim400~\mathrm{meV}$~\cite{casto2015strong}. The substantial reduction in $E_{\mathrm{a}}$ for the post-annealed sample points to a significant weakening of the energy barrier to thermally activated charge transport. Given the preserved long-range crystal structure [Figs. \ref{Physical_characterizations}(a) and \ref{Physical_characterizations}(b)], this suggests that the post-annealing-induced atomic rearrangement may have modified the local electronic environment, thereby facilitating charge conduction and accounting for the reduced resistance in the sample.

The deviation from Arrhenius behavior at low temperatures motivates the consideration of hopping-mediated charge transport. The generalized transport mechanism can be described by $R \propto \exp\left[\left(\frac{T_0}{T}\right)^p\right]$, where ($T_0$) is the characteristic temperature and ($p$) is the transport exponent determined by the nature of carrier localization, electronic interactions, and effective dimensionality of the hopping process. The characteristic values of $p$ = 1, 1/2, 1/3, and 1/4 correspond to Arrhenius-type activated transport, Efros–Shklovskii variable-range hopping (VRH), two-dimensional Mott VRH, and three-dimensional Mott VRH, respectively. To investigate the dominant low-temperature charge transport mechanism without imposing a predefined transport exponent, we employed the reduced activation energy (Zabrodskii) analysis, defined as $W(T) = -\frac{d \ln R}{d \ln T}$, which represents the effective transport activation energy normalized by the thermal energy ($k_BT$)~\cite{zabrodskii1984low}. For a generalized transport law, the reduced activation energy follows $W = p\left(\frac{T_0}{T}\right)^p$, yielding a straight line of slope $-p$  for $(\ln W)$ versus $(\ln T)$ plot, see Fig. \ref{ET}(c). Consequently, $W$ must therefore increase on cooling for the standard hopping or activation mechanism. We restrict the fit to the 6 to 28 K temperature window only to avoid the resistance anomaly related to critical spin fluctuations near $T_{\mathrm{C}}$ ($\approx 33\text{–}36\text{ K}$), thereby isolating a stable, low-energy quantum hopping regime free from dynamic spin-disorder scattering.

\begin{figure*}
  \centering
  \includegraphics[width=0.85\linewidth]{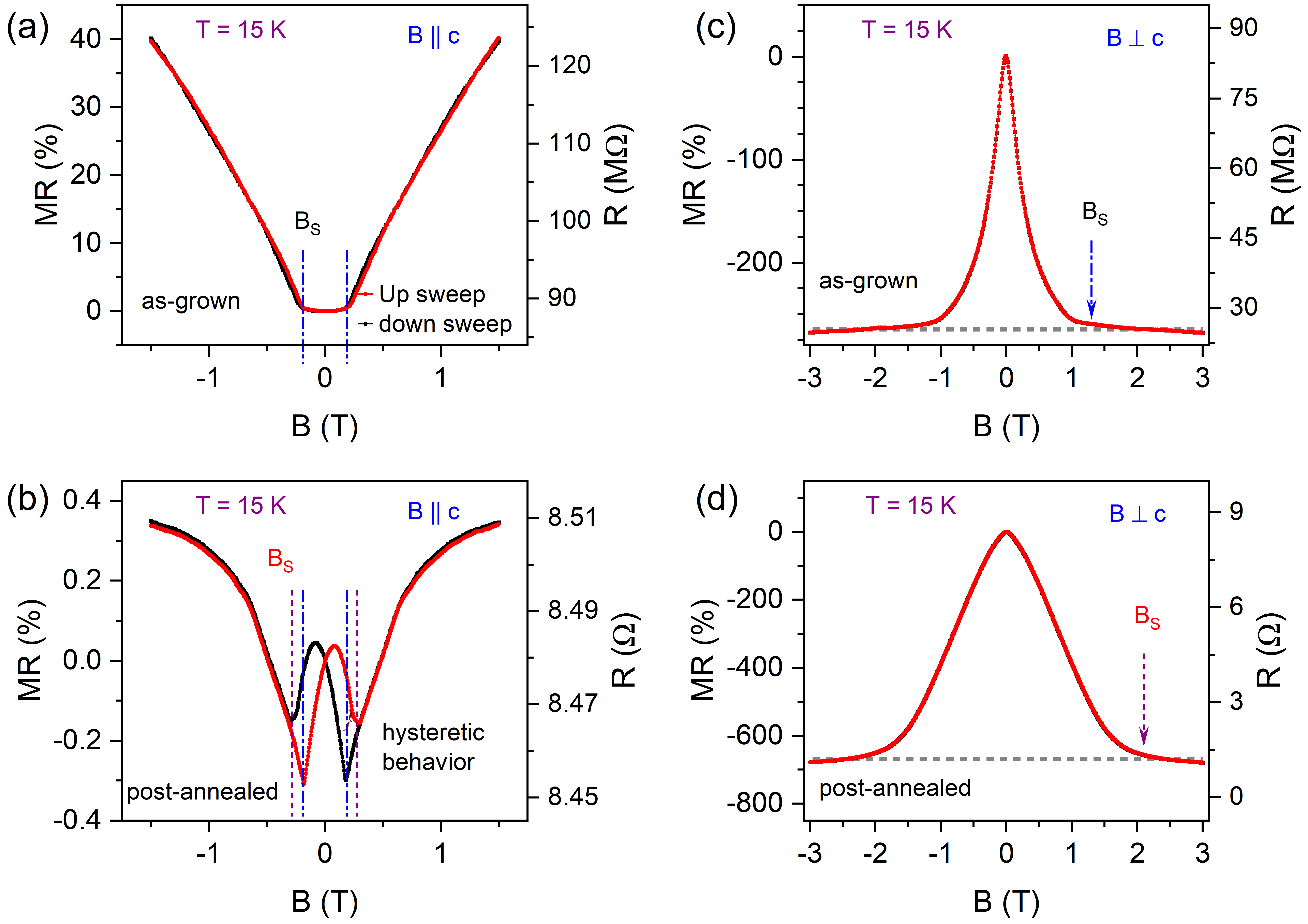}
  \caption{Field-dependent variation of MR and corresponding longitudinal resistance, measured for (a, b) $B \parallel c$ and (c, d) $B \perp c$ configurations in both the as-grown (a, c) and post-annealed (b, d) samples.}
  \label{MR}
\end{figure*}

For post-annealed CST, a linear fit to the $\ln(W)$ vs. $\ln(T)$ data [Fig.~\ref{ET}(c)] yields an exact exponent of $p = 1/2.7$, very close to $p$=1/3 in the low-temperature region, thus supporting the presence of a 2D Mott VRH mechanism~\cite{mott1969conduction,efros1975coulomb}. This behavior is further confirmed by fitting ln$(R)$ vs. $T^{-1/3}$ directly [Fig.~\ref{ET}(d)], where the 2D Mott law reproduces the data within 0.5\% rms—a three-fold improvement over the Efros–Shklovskii ($p = 1/2$) and 3D Mott ($p = 1/4$) laws. As the Mott VRH conduction strictly requires a finite density of localized electronic states at the $E_{\rm{F}}$, the agreement of the low-temperature transport data with the Mott VRH model strongly suggests that post-annealing shifts $E_{\rm{F}}$ into a narrow band of localized, defect-derived states. In contrast, the as-grown sample exhibits an opposite trend in the same temperature window; the value of $W$ decreases continuously upon cooling below $T_{\mathrm{C}}$ [Fig. \ref{ET}(c)]. Standard hopping or activation laws cannot describe this behavior. Consequently, the as-grown crystal deviates from all standard models [Fig. \ref{ET}(d)], indicating an insufficient concentration of charge carriers to sustain a hopping mechanism. Instead, this behavior represents the characteristic signature of transport through a disorder-broadened shallow impurity band or band-tail states, where carriers successively occupy lower-energy pathways as the thermal energy is reduced~\cite{voigt2021mitigation}.

The substantial reduction in resistance and activation energy, as well as the increase in $K_u$ following post-growth annealing, provide an opportunity to investigate the coupling between charge conduction and magnetic ordering within the ferromagnetic region ($T < T_{\rm{C}}$). Figure \ref{MR} shows the field-dependent longitudinal resistance of both (as-grown and post-annealed) samples for $B \parallel c$ and $B \perp c$. For $B \parallel c$, the sample shows positive MR (pMR) [Figs. \ref{MR}(a) and \ref{MR}(b)], while negative MR (nMR) [Figs. \ref{MR}(c) and \ref{MR}(d)] is observed when $B \perp c$. Therefore, we use conventional MR definition~\cite{li2022coexistence} for $B \parallel c$ and field-normalized MR formulation~\cite{singha2023colossal} for $B \perp c$, as the usual conversion restricts the large negative MR to $-100$\% limit. The exact MR formulae used are,
\begin{equation}
    \mathrm{Conventional\ MR}(\%) = \frac{R_B - R_{0}}{R_0} \times 100\%,
    \label{conventional_MR}
\end{equation}
and 
\begin{equation}
    \mathrm{Field\ normalized\ MR}(\%) = \frac{R_B - R_{0}}{R_B} \times 100\%,
    \label{unconventional_MR}
\end{equation}
respectively, for observed pMR [Figs. \ref{MR}(a) and \ref{MR}(b)] and nMR [Figs. \ref{MR}(c) and \ref{MR}(d)]. As shown in Fig. \ref{MR}(a), for $B \parallel c$, the MR profile at $15~\mathrm{K}$ uncovers two distinct magnetotransport regimes across ($B_{\mathrm{S}}$), revealing a clear decoupling of dominant spin and orbital transport regimes~\cite{li2022coexistence}. For as-grown CST [Fig. \ref{MR} (a)], the longitudinal MR exhibits a crossover at $\mathrm{B_{S}\approx \pm 0.2\ T}$. For $B > B_{\mathrm{S}}$, where the spin structure is rigidly locked, we observe non-saturating pMR with contribution primarily from the conventional Lorentz-force-driven orbital scattering~\cite{gausepohl1995magnetoresistance}. 

In the low-field regime ($|B|\le B_{\mathrm{S}}$), a featureless near-zero MR plateau is observed, which indicates a cancellation of nMR (originating from the intrinsic spin-dependent scattering) and pMR components. These results are consistent with prior studies that observed coexisting MR behavior in this system ~\cite{li2022coexistence}. Following annealing, this low-$B$ region, interestingly, shows a transition from a featureless plateau to a hysteretic, butterfly-shaped hump [Fig. \ref{MR}(b)], attributed mainly to the improved conductivity in the sample. These minima fall within the magnetization-reversal field as shown in [Fig. \ref{MH_MT_all}(c)]. Near the coercive field, the multi-domain state maximizes spin disorder and domain-wall density, thereby increasing spin-dependent scattering and producing resistance maxima that switch with the direction of the $B$ sweep, as the domain configuration is history-dependent ~\cite{levy1997resistivity}. Near $B_S$, the resistance minima reflect the suppression of contribution from domain walls as they are progressively eliminated.

A remarkable reduction in pMR from 40\% in the as-grown sample to 0.35\% in the post-annealed sample at $B=1.5 \, \mathrm{T}$, is attributed to a fundamental shift in the conduction mechanism to the emerging 2D Mott VRH regime upon annealing. In the modified transport mechanism (2D Mott VRH), the charge transport occurs through hopping among the localized electronic states near $E_{\mathrm{F}}$. An applied magnetic field can modify the spatial overlap and interference of hopping paths, together with the spin-dependent hopping.  This gives rise to a competing contribution to the observed MR~\cite{meir1996universal, raikh1992mechanisms}, and thus results in a reduced MR. This considerable reduction in pMR background enables a more distinctly resolved observation of resistance variation associated with the field-induced magnetic reconfiguration in the subsaturation regime $\left(|B| < B_s\right)$. The correlation between the magnetotransport and magnetization response reveals the sensitivity of charge transport to the field-induced evolution in the magnetic configuration. Consequently, post-growth annealing not only enhances electrical conductivity but also enables magnetotransport to serve as a sensitive electrical readout of magnetic reconfiguration, which remains largely inaccessible in the highly resistive as-grown crystal.

To elucidate the direct coupling between charge transport and magnetic anisotropy, longitudinal MR measurements were also performed with $B \perp c$ at $15~\mathrm{K}$, as shown in Figs. \ref{MR}(c) and \ref{MR}(d). For $B \perp c$, both the as-grown and post-annealed CST samples exhibit a large magnitude of nMR across the extended field region compared to $B \parallel c$, consistent with the $B_S$ estimated independently from the magnetization investigation [Figs. \ref{MH_MT_all}(c) and \ref{MH_MT_all}(d)]. Here, the MR transits into a highly sensitive regime, characterized by an enhanced absolute value of $\mathrm{MR}\,\%$ change, calculated using Eq. \ref{unconventional_MR}, and an extended saturation path. The as-grown crystal [Fig. \ref{MR}(c)] exhibits a relatively sharp, abrupt transition that saturates at approximately $\sim1.3~\mathrm{T}$, signifying sudden spin-flipping across a rigid out-of-plane easy c-axis. On the other hand, the post-annealed sample [Fig. \ref{MR}(d)] shows a more gradual, curvilinear evolution towards a higher saturation field near $\sim 2.1~\mathrm{T}$. Given the out-of-plane magnetic easy axis of CST, rotating the magnetic moments costs anisotropy energy; the MR saturation field directly measures the system's anisotropy energy; its shift from $\sim 1.3~\mathrm{T}$ to  $\sim 2.1~\mathrm{T}$ independently confirms, via transport measurements, the anisotropy enhancement deduced from magnetization. Notably, the field-normalized nMR peaks at approximately $270$ \% for the as-grown sample, whereas the post-annealed sample drives to a colossal nMR response of nearly $685$ \% (Supporting Information Fig.~S8). This simultaneous evolution of MR value and saturation field indicates a modified sensitivity of charge conduction to the magnetic configuration, potentially due to spin-dependent scattering or hopping processes ~\cite{haas1968spin,agam2014spin}.

The pronounced modulation of magnetic ordering [Fig. \ref{MH_MT_all}] and electronic transport [Figs.~\ref{ET} and \ref{MR}] following annealing, despite the absence of appreciable changes in the long-range crystal structure and overall composition [Fig. \ref{Physical_characterizations}], suggests the presence of microscopic modifications that remain unresolved by conventional structural and compositional characterization [Fig.~\ref{Physical_characterizations}] techniques. The thermal treatment can promote atomic rearrangements and modify the concentration, distribution, and configuration of point defects without necessarily disrupting the long-range crystalline order~\cite{blades2020thermally,schuler2019large}. Previous studies have demonstrated that such local structural defects can substantially modify the electronic structure and charge-transport characteristics of CST and related layered semiconductors \cite{liu2022short,hao2018atomic,zhang2021imaging}. Moreover, the sensitivity of magnetic exchange interactions to the local atomic coordination in $\mathrm{Cr}$-based vdW magnets suggests that defect-induced modifications of the local bonding environment may also influence their magnetic properties \cite{achinuq2022covalent,wang2019giant,sadhukhan2022spin}. These considerations suggest that the pronounced modulation in magnetic anisotropy, electrical conductivity, and magnetotransport behavior of the CST sample post-annealing is accompanied by the redistribution of native defects and local atomic reconstruction.

\subsection{Atomic-scale defect landscape after annealing and defect energetics}

\begin{figure*}
  \centering
  \includegraphics[width=0.9\linewidth]{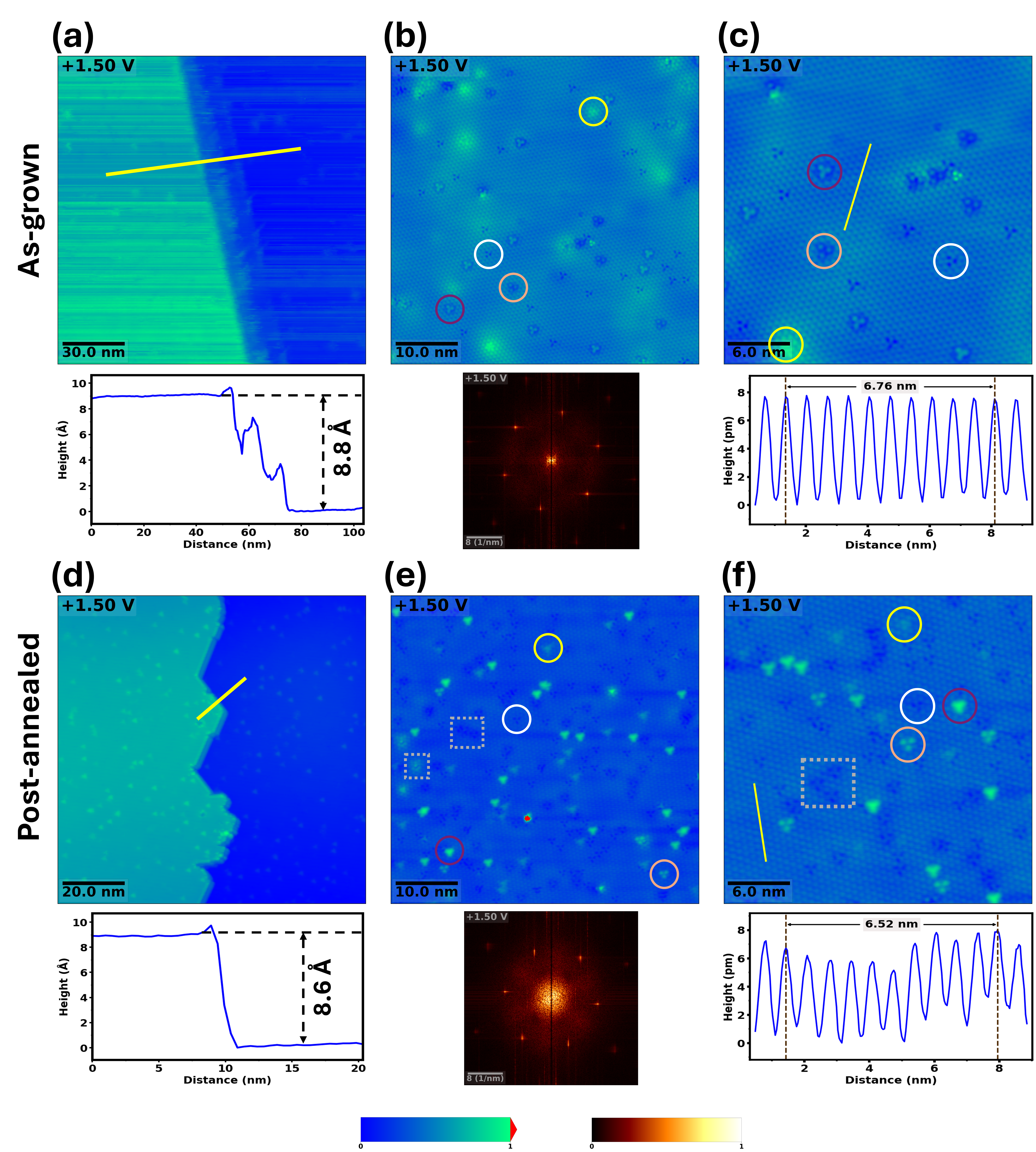}
  \caption
  {All STM measurements were performed at liquid nitrogen temperature $(\approx 77.2 \, K)$. The figure shows the topographic information of the as-grown (a-c) and post-annealed (d-f) samples. (a) Large-area topographic image displaying atomically flat terraces; the line profile (bottom) taken across the terraces shows a terrace height of $8.8 \text{ \AA}$. (b) Atomically resolved topography of the as-grown sample $(50 nm \times 50 nm,V_s = +1.5\ V, I_t =100 \ pA)$, revealing several types of defects on the surface. Corresponding FFT image (bottom) (c) Zoomed-in image, with line profile (bottom) taken on the surface (d) Large-area topographic image of the post-annealed sample, revealing a unit cell terrace height of $8.6\text{ \AA}$ (bottom). (e) Atomically resolved topography of the post-annealed sample$(50 nm \times 50 nm,V_s = +1.5\ V, I_t =190 \ pA)$, with corresponding FFT image (bottom) (f) Zoomed-in image, with line profile (bottom)}
  \label{fig:STM}
\end{figure*}

To investigate the microscopic origin of atomic-scale defect configurations and their evolution upon annealing, we performed scanning tunneling microscopy (STM) at $77 \ K$.
Previous STM studies on CST and other related Cr-based vdW ferromagnetic semiconductors have demonstrated the feasibility of resolving the atomic-scale defects on freshly cleaved surfaces ~\cite{liu2022short,hao2018atomic,zhang2021imaging}. Furthermore, the electrical conductivity of the as-grown sample, with its further enhancement upon post-annealing, was sufficient to sustain the tunneling at $77 \ K$, allowing a direct comparison of spatial distribution and morphology of defects in both crystals. STM measurements were performed on freshly cleaved CST surfaces under UHV conditions (base pressure $< 2 \times 10^{-10}$ mbar) at $77.2\ K$. Both as-grown and post-annealed crystals cleave readily owing to the weak vdW coupling between adjacent Te layers, exposing a hexagonal atomic lattice with a Te-terminated surface\cite{liu2022short,hao2018atomic} Fig. \ref{fig:STM}.




The constant-current topography of the as-grown CST crystal [Fig. \ref{fig:STM}(a)] displays atomically flat terraces extending over $\approx 200 \ nm$.  The line profile measured across the terraces yields a step height of $8.8 \text{ \AA} $, close to the thickness of a single monolayer of CST single crystal~\cite{lin2016ultrathin}. A high-resolution topography of a $(50\,\mathrm{nm} \times 50\,\mathrm{nm})$ area [Fig.~\ref{fig:STM}(b), $V_{bias}= +1.5\ V, 100\ pA $] reveals a triangular lattice structure on the \textit{ab} plane. The fast Fourier transform (FFT) [bottom, Fig.~\ref{fig:STM}(b)] confirms the six fold symmetry, as expected for the Te sub-lattice. A line profile on the zoomed in atomic resolution image [Fig.~\ref{fig:STM}(c)] gives an in plane Te-Te nearest neighbor distance of $6.76 \pm 0.05  \text{\AA}$, in agreement with the bulk value \cite{liu2022short}.


The ordered lattice of the as-grown crystal surface hosts mainly four distinct types of point defects, identified by their apparent shape and contrast in [Fig.~\ref{fig:STM}(b),(c)]. Type-I defects (white circle) appear as localized dark triangular depressions and are attributed to subsurface Te vacancies $(V_{Te})$\cite{li2021ordered}.  Type-II defects (magenta circle) are bright triangular protrusions, probably corresponding to individual Cr atoms replacing Te atoms at the top Te sub-lattice $(Cr_{Te})$\cite{lee2015imaging,hao2018atomic,zhang2018electronic}. Type-III defects (yellow circle) appears as localized triangular bumps on the surface, most likely Cr/Si atoms at interstitial sites ($Cr_i/Si_i$) \cite{dai2016toward}. Type-IV defects (orange circle) appears as localized protrusion with three distinct lobes on the surface, most likely subsurface Si vacancy $(V_{Si})$ \cite{casado2022atomic}.

\begin{figure}
  \centering
  \includegraphics[width=0.9\linewidth]{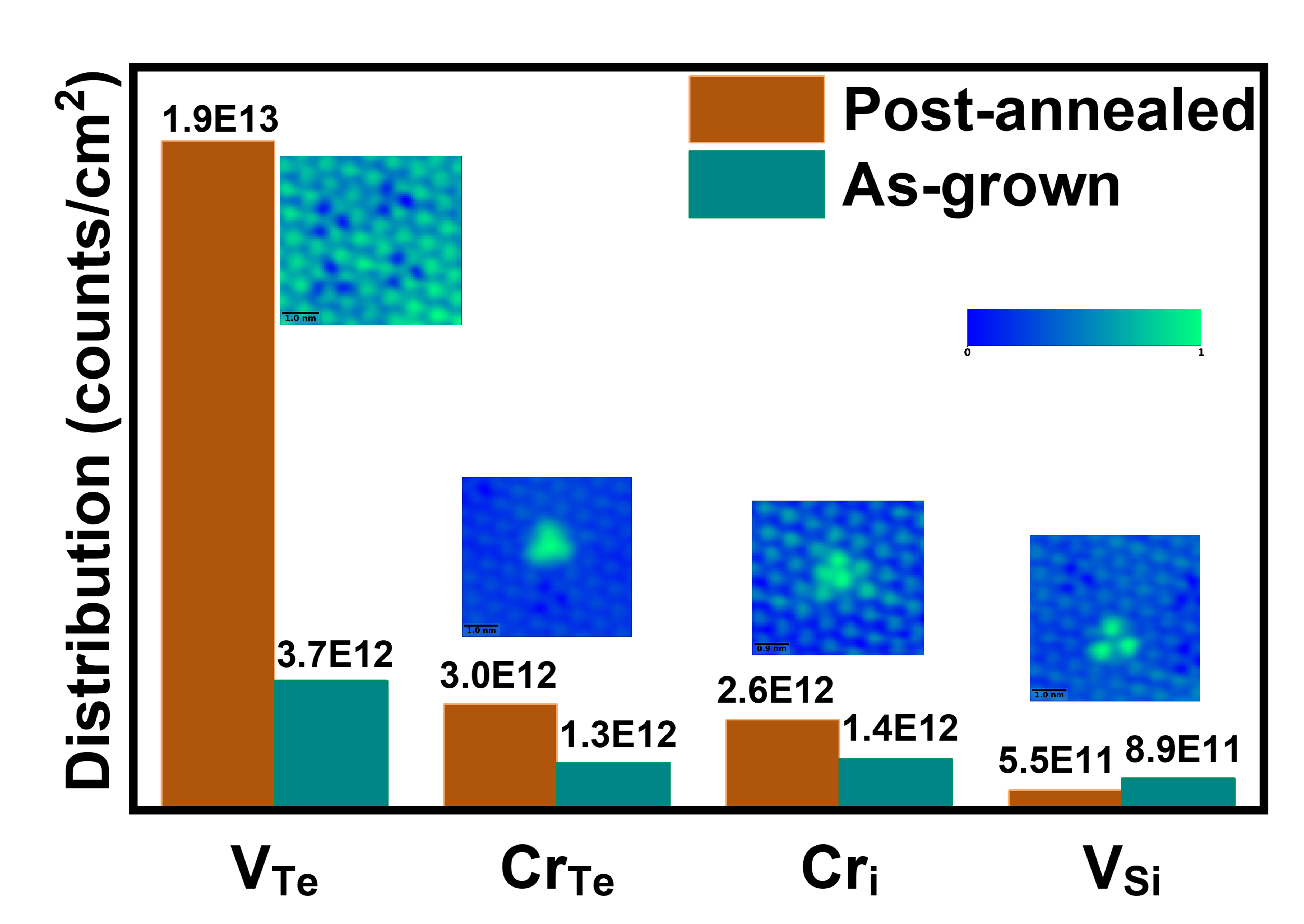}
  \caption{Comparison of defect distribution of as-grown and post-annealed sample}
  \label{fig:def_stat}
\end{figure}


Similar terrace height $(8.6 \text{ \AA})$ and defects has been observed in the post-annealed sample [Fig.~\ref{fig:STM}(d),(e)]. However, the zoomed-in image $V_{bias}= +1.5\ V, 190\ pA $] in  Fig.~\ref{fig:STM}(e) and Fig.~\ref{fig:STM}(f) shows that Type-I defects appear to be more prominent on the surface, with their density increasing from $3.7 \times 10^{12}\ cm^{-2}$ to $1.9 \times 10^{13}\ cm^{-2}$ along with a slight increase in Type-II and Type-III defects. The number of Type-IV defect decreases in the annealed sample [Fig.~\ref{fig:def_stat}]. Several additional defect types (grey squares) are observed, possibly arising from Cr or Si migration to other lattice sites; their identification is left for future work. Notably, the in-plane lattice constant extracted from the post-annealed sample is $6.52\pm 0.05 \text{\AA}$   Fig.~\ref{fig:STM}(f),  which is $3.55\%$ smaller than that of the as-grown crystal $6.76\pm 0.05 \text{\AA}$ , indicating an annealing induced lattice contraction. Such compression may strengthen the magnetic exchange interactions and the magneto-crystalline anisotropy, which would be consistent with the enhanced $T_c$ observed in our magnetization measurements [Fig.~\ref{MH_MT_all}].

The lattice contraction accompanied by the increased density of Te-vacancy features suggests that annealing drives the crystal towards Te deficiency. To examine the energetics of the observed defects, we have calculated the formation energies $(E_f$ of native defects in an 80-atom $\mathrm{Cr_{16}Si_{16}Te_{48}}$ supercell, including spin-orbit coupling (SOC) [See Table \ref{tab:defect_formation_energy}]. In the elemental-reference limit $\left(\Delta \mu_i = 0\right)$ the $E_{\rm{f}}$ increase in the order $V_{\mathrm{Si}} \, (0.430\,\mathrm{eV}) < V_{\mathrm{Cr}} \, (1.696\,\mathrm{eV}) < V_{\mathrm{Te}} \, (2.351\,\mathrm{eV}) < \mathrm{Cr}_i \, (2.849\,\mathrm{eV})$. The low cost of $V_{Si}$ arises because removing Si from an $[Si_2Te_6]^{6-}$ unit breaks only one Si-Si and three Si-Te bonds and allows the Te framework to relax substantially. In contrast, $V_{Te}$ removes a ligand shared by two $CrTe_6$ octahedra and $Cr_i$ places Cr in a non-native  coordination environment, both of which are energetically more costly. 
Note that $V_{Si}$ and $V_{Cr}$ reside beneath the Te-terminated surface and are therefore not directly accessible to STM, so they don't appear among the defect types identified in  [Fig.~\ref{fig:STM}(c),(f)]. The elemental-reference ordering does not by itself predict the defect populations, since $E_f$ depends on the chemical potentials set by the growth and annealing conditions. For the Te vacancy, 

\begin{equation}
E_{\text{f}}(V_{\text{Te}}) = 2.351 \text{ eV} + \Delta\mu_{\text{Te}},
\end{equation}

where $\Delta\mu_{\text{Te}} \leq 0$ is referenced to elemental Te and is bounded below by the formation enthalpy of $Cr_2Si_2Te_6$. Te loss during annealing drives the crystal towards Te-poor conditions and lowers $E_f (V_{Te})$ one-to-one with $\Delta\mu_{\rm{Te}}$, which is consistent with the increase in type-I $(V_{Te})$ defects in the post-annealed crystals.

The actual retained defect density is further governed by kinetics, including defect mobility at the annealing temperature, Te desorption from the surface, trapping, and quenching. So the increased density of $ V _ {Te} $-related defects after annealing seems to be associated with thermally activated Te desorption. Previous reports also suggest that the thermally activated Te loss during annealing favors the formation of dominating Te-vacancy related defects in layered tellurides ~\cite{okello2024atomistic, hou2020te}. The combined configurations provide a measure of defect interaction that is independent of the chemical potentials. The reaction energy for the formation of the $\mathrm{V_{Te}+Cr_i}$ configuration from the isolated defects is $\Delta E_{\text{assoc}}$ = -0.897 \text{eV}, approximately twice that for $\mathrm{V_{Cr}+Cr_i}$ (-0.474 $\text{ eV}$). Since both the isolated and the combined configurations were fully relaxed, this value is a reaction energy rather than a nearest-neighbor binding energy: in the relaxed $V_{Te} + Cr_i$ cell, the interstitial $Cr$ is located $\approx 6.1 \text{ \AA}$ from the vacancy, on the opposite side of the vdW gap, and occupies a different site than in the isolated $\text{Cr}_i$ cell. 
$\Delta E_{\text{assoc}}$ therefore includes the change of interstitial site as well as the lattice relaxation related to it. 
For the SOC dataset alone, the $E_{\rm{f}}$ of the $V_{Te} + Cr_i$ complex (2.505 \text{eV}) is lower than that of an isolated $Cr_i$ (2.849 \text{eV}). A Te-deficient environment therefore substantially stabilizes redistributed Cr. 

\begin{table}[htbp]
\centering
\caption{Calculated defect formation energies ($E_f$) for different defect configurations in $\mathrm{Cr_2Si_2Te_6}$.}
\label{tab:defect_formation_energy}
\begingroup
\renewcommand{\arraystretch}{1.5} 
\begin{tabular}{ll}
\hline
\hline
\textbf{Configuration} & \textbf{$E_f$ (eV)} \\
\hline
$V_{\mathrm{Si}}$ & 0.430 \\

$V_{\mathrm{Cr}}$ & 1.696 \\

$V_{\mathrm{Te}}$ & 2.351 \\

$\mathrm{Cr}_i$ & 2.849 \\

$V_{\mathrm{Te}}+\mathrm{Cr}_i$ & 2.505 \\

$V_{\mathrm{Cr}}+\mathrm{Cr}_i$ & 4.639 \\
\hline
\hline
\end{tabular}
\endgroup
\end{table}


\subsection{The microscopic origin of observed modulations in the magnetic and magnetotransport properties of thermally treated CST}

The atomic-scale defect reconstruction revealed by STM topography images [Fig. \ref{fig:STM}], provides a microscopic basis for understanding the pronounced annealing-induced modifications in the magnetic and electronic transport properties of CST. The intact average crystalline structure, together with the local defect reconfiguration, suggests that these modifications are predominantly caused by changes in the local atomic and electronic environments. The enhanced density of defects related to Te vacancies and possible Cr reconstruction can substantially perturb the local Cr-Te bonding environment, responsible for magnetic exchange interactions in the system.

The ferromagnetic ordering in CST is governed by the dominant Te-mediated $\mathrm{Cr-Te-Cr}$ superexchange, which competes with the antiferromagnetic direct $\mathrm{Cr-Cr}$ exchange, both of which are sensitive to the local bonding geometry and orbital overlap ~\cite{zhang2019unveiling}. Given the strong spin–lattice coupling in CST, Te-vacancy-associated relaxation of the $\mathrm{CrTe_6}$ octahedral coordination modifies the $\mathrm{Cr}\,(3d)\text{--}\mathrm{Te}\,(5p)$ hybridization~\cite{achinuq2022covalent} and, consequently, balance the competing exchange interactions. The concurrent increase in $\theta_{\mathrm{CW}}/T_{\mathrm{C}}$ from 1.69 to 1.94 further indicates a modification of the characteristic exchange scale leading to coexistence of short-range and predominantly long-range magnetic ordering. Furthermore, the magnetocrystalline anisotropy has a contribution from the ligand-mediated spin–orbit coupling, making the magnetic energy sensitive to changes in the local Cr-Te environment~\cite{kim2019giant,achinuq2022covalent}. Consequently, the vacancy-associated collective reconstruction of the exchange network and local electronic environment thus provides a plausible microscopic basis for the enhanced $T_\mathrm{C}$ and magnetocrystalline anisotropy in the post-annealed CST. In addition, the defect-induced variations in the local magnetic
energy landscape enhance the energy barriers for domain-wall pinning and potentially contribute to the pronounced magnetic hysteresis observed for $B\parallel c$ ~\cite{Tian2019, Sun2021CrBr3Domains, yu2026competing}.

Beyond modifying the magnetic interactions, the same point defect-induced atomic rearrangements reconstruct the low-energy electronic structure by introducing in-gap states and redistribute the spectral weight near the band edges and hence modify the energetic barriers governing charge conduction. Previous reports on CST have demonstrated that the defect-associated short-range structural order can significantly reduce the electronic band gap and enhance electrical conduction ~\cite{liu2022short}, while first-principle calculations have predicted electronic reconstruction with various defect configurations ~\cite{cheng2018robust}. In the present case, the annealing-induced defect reconfigurations and associated modifications of $\mathrm{Cr}\,(3d)\text{--}\mathrm{Te}\,(5p)$ hybridization alter the density and spatial distribution of accessible electronic states near $E_{\mathrm{F}}$ and therefore account for the reduced effective activation energy and facilitate the hopping-dependent transport at low temperature, as concluded from R-T data fitting. The 2D Mott VRH behavior observed at low temperatures consequently arises from the phonon-assisted hopping between these localized electronic states available near $E_{\mathrm{F}}$. These available states near $E_{\mathrm{F}}$, required for VRH, substantially induce a spin-dependent hopping, which modifies the orbital contribution responsible for pMR and causes a drastic drop in the MR $\%$ value post-annealing. This reduced pMR background in the post-annealed crystal makes the spin-dependent negative MR contribution more prominent within the subsaturation regime, thereby rendering charge transport sensitive to magnetic reconfiguration. These considerations motivate first-principles investigations to elucidate the microscopic origin of the coupled magnetic and electronic modifications observed upon annealing.

\section{Theoretical framework}
\begin{figure*}
  \centering
  \includegraphics[width=0.95\linewidth]{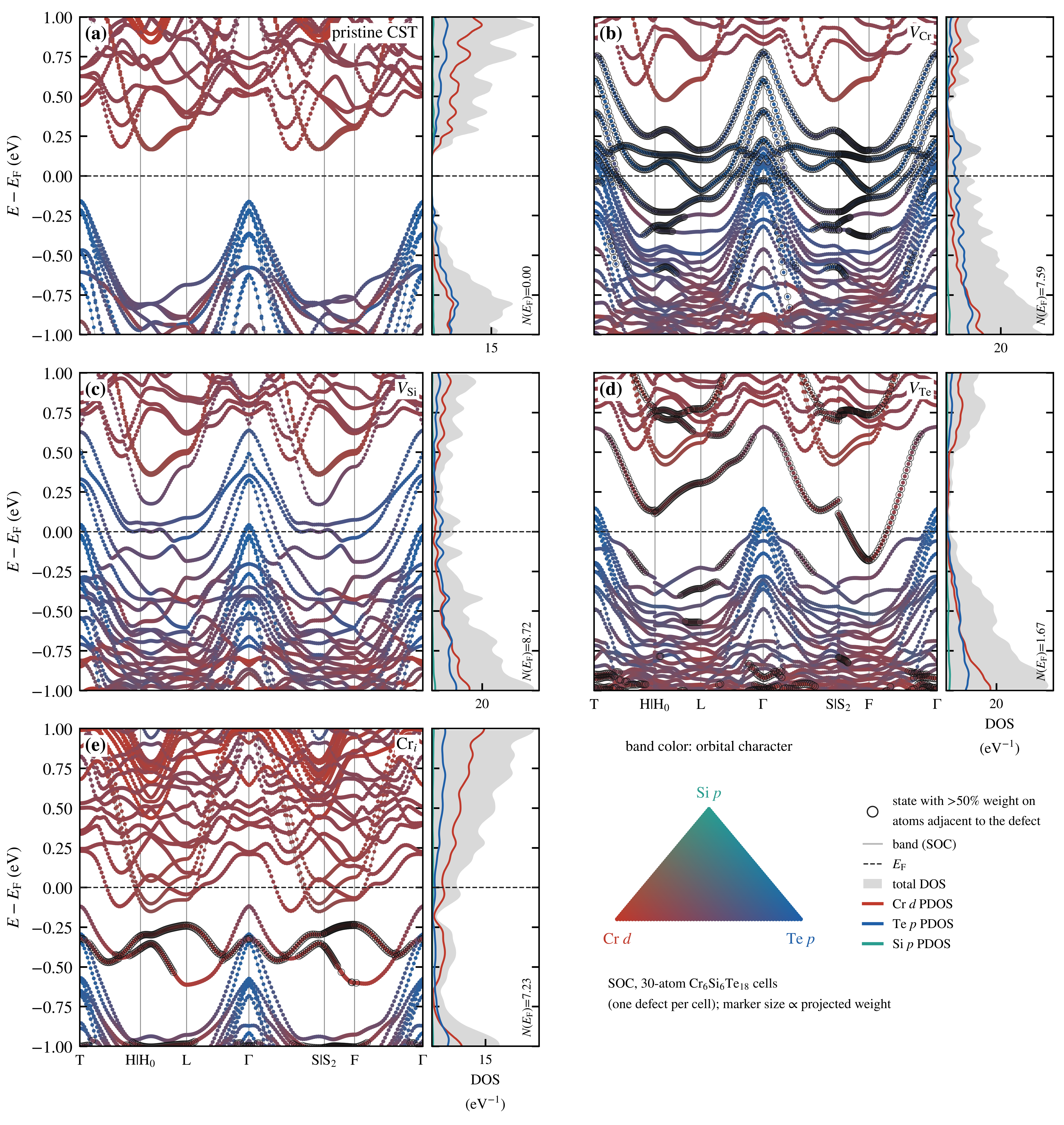}
  \caption{ SOC band structures (a)-(e) and alongside orbital-projected densities of states of pristine CST and of the $V_{\mathrm{Cr}}$, $V_{\mathrm{Si}}$, $V_{\mathrm{Te}}$, and $\mathrm{Cr}_i$ configurations in the 30-atom $\mathrm{Cr}_6\mathrm{Si}_6\mathrm{Te}_{18}$ cell. The shaded area is the total DOS; red, blue, and green curves are the $\mathrm{Cr}\ d,\ \mathrm{Te}\ p,\ \text{and}\ \mathrm{Si}\ p$ projections, respectively. Energies are referenced to the self-consistent Fermi level (dashed lines).}
  \label{Band diagram and DOS.png}
\end{figure*}

We established the thermodynamic stability of the experimentally observed vacancy defects and their microscopic impact on the magnetic and transport properties of the sample. To understand the effect of the native defects on the low-energy electronic structure, we computed SOC band structures and orbital-projected densities of states (PDOS) for pristine CST [Fig. \ref{Band diagram and DOS.png} (a)] and for each of the isolated defects [Figs. \ref{Band diagram and DOS.png}(b) to \ref{Band diagram and DOS.png}(e)] in a 30-atom $\mathrm{Cr_6Si_6Te_{18}}$ cell.

Our calculations for electronic band structure and corresponding projected density of states (PDOS) show that the pristine CST is a semiconductor with a minimum energy separation of $0.32~\text{eV}$ between occupied and unoccupied states along the high-symmetry path [Fig. \ref{Band diagram and DOS.png} (a)]. The top of the valence manifold is a covalent Te $p$–Cr $d$ mixture with predominant Te $p$ character ($\approx 60\%$ Te $p$, $\approx 30\%$ Cr $d$), whereas the bottom of the conduction manifold is dominated by Cr $d$ states $(\approx 70\%)$ illustrated in the total and PDOS for pristine CST, as expected for octahedrally coordinated $\mathrm{Cr}^{3+}\,(3d^3)$ with strongly covalent $\mathrm{Cr}\text{-}\mathrm{Te}$ bonding. Because semi-local Perdew-Burke-Ernzerhof (PBE) underestimates band gaps, we focus on the defect-induced changes of the low-energy spectrum rather than on absolute gap values.

In the relatively high defect concentrations considered in the supercell calculations, all four defects effectively reduce the indirect band gap within the numerical resolution of the concentrated models. The minimum band gap separation changes to $0.46~\text{meV for } V_{\mathrm{Cr}}, \ 0.50~\text{meV for } V_{\mathrm{Si}}, \ 3.36~\text{meV for } V_{\mathrm{Te}}$, and $\ 0.20~\text{meV for } \mathrm{Cr}_i$ [Figs. \ref{Band diagram and DOS.png} (b)–(e)]~\cite{SM}. Consequently, the DOS at $E_{\rm{F}}$, which vanishes in pristine CST, increases to 7.59, 8.72, 1.67, and 7.23 states $\mathrm{eV}^{-1}$ [right panels of Figs. \ref{Band diagram and DOS.png}(b)–\ref{Band diagram and DOS.png}(e)], respectively. However, the microscopic route to this metallic-like state varies qualitatively among the different defects and follows the formal electron count of each defect in the ionic limit ($\mathrm{Cr}^{3+}$, $\mathrm{Te}^{2-}$, and $[\mathrm{Si}_2\mathrm{Te}_6]^{6-}$). Our first-principles calculations reveal that acceptor-like cation vacancies ($\mathrm{V_{Cr}}$, $\mathrm{V_{Si}}$) shift $E_{\rm{F}}$ into the valence manifold, and the states at $E_{\rm{F}}$ acquire enhanced Te $p$ character (up to $\approx 84\%$ for $\mathrm{V_{Cr}}$, compared with  $\le 65\%$ at the pristine valence-band top), where the generated holes localize predominantly on surrounding Te $p$-orbitals around the vacancy. 

Conversely, donor-like $\mathrm{Cr}_i$ push the $E_{\rm{F}}$ into the lower part of the conduction manifold. The band crossing  $E_{\rm{F}}$ retain the predominant Cr $d$ character ($\approx 67\%$  Cr $d$) of the pristine conduction-band edge and exhibits pronounced  Cr $d$ PDOS at $E_{\rm{F}}$ (3.14 states $\text{eV}^{-1}$). Thus opening a narrow, highly localized transport channel facilitating low-energy charge transport. Distinct from the conventional donor, the Te vacancy ($\mathrm{V_{Te}}$) perturbs the local Cr coordination and local crystal-field environment, lowering a predominantly Cr $d$-derived band ($\approx 61\%$  Cr $d$) down to $\approx0.18$ $\text{eV}$ below $E_{\rm{F}}$. The resulting nearly gapless electronic structure exhibits a low DOS at $E_{\rm{F}}$ 1.67 states $\text{eV}^{-1}$) [Fig. \ref{Band diagram and DOS.png} (d)], with mixed Te ($p$)  and Cr ($d$) contributions, suggesting a vacancy-induced reconstruction of Cr–Te hybridization rather than conventional carrier doping. Ultimately, in all defect-driven cases, the states at $E_{\rm{F}}$ are not rigidly shifted from the state of $E_{\rm{F}}$ of the as-grown CST: their orbital composition is modified by the defect potential, and in the concentrated periodic cells, the wave functions of neighboring defect images overlap and hybridize with the host band edges, producing dispersive defect-derived bands near $E_{\rm{F}}$. At the much lower defect concentrations relevant to experiment, and with spatial disorder, these defect-derived states are expected to be considerably narrower and partly localized ~\cite{anderson1958absence}.

At lower defect concentrations in the experiments, along with their non-periodic spatial distribution, these defect-driven states are expected to be narrow and partially localized~\cite{anderson1958absence}. The appropriate interpretation is one of defect-induced incipient metallicity, wherein the native defects introduce substantial electronic spectral weight near $E_{\rm{F}}$. In the dilute defect limit, reduced interdefect wave-function overlap and their spatial disorder favor the localization of these states, providing a microscopic basis for emergent hopping-dependent conduction in the post-annealed sample without bulk metallization. The availability of a finite density of localized states required for 2D Mott VRH also accounts for the apparent reduction in $E_a$ by a factor of $\approx 20$. In contrast, the as-grown crystal, which contains very fewer defects, conducts via intrinsic and defect-level activation. Bader analysis and a fixed-geometry charge-density difference further demonstrate that the $V_{\mathrm{Te}}$ + $\text{Cr}_{i}$ complex is isoelectronic with the pristine lattice in total, but it substantially redistributes charge locally via Cr $d$–Te $p$ bond polarization. This local rearrangement, illustrated in, is related to the energy stabilization of the combined structure, and it rules out a description based only on rigid-band doping or a fixed $\text{Cr}^{2+}$ fraction.

Besides charge transport, we expand our atomistic framework to calculate the effect of these defect-induced states on the local and global spin configuration of the material. Within the SOC calculations, the pristine CST exhibits an out-of-plane supercell moment $\rm{M}_z = 48.17\,\mu_B$, i.e., 3.01 $\mu_B$ per Cr, consistent with $\mathrm{Cr}^{3+}$ (S = 3/2) and ferromagnetic order stabilized by near-$90^\circ$ Cr–Te–Cr super-exchange~\cite{goodenough1955theory, kanamori1959superexchange}. All considered defects reduce $M_z$ by amounts ranging from 0.07 $\mu_B$ for $V_{\mathrm{Te}}$ to 9.80 $\mu_B$ for $V_{\mathrm{Cr}}$. This reduction is driven by modifications to the magnitude of the local moments and antiparallel polarization rather than by canting away from the easy axis; the in-plane components remain below 0.19 $\mu_B$ across all configurations, and $|M|$ agrees with $M_z$ to within 0.01 $\mu_B$. The magnetic response is strongly non-additive. The Te vacancy most clearly separates local from global behavior: although $V_{\mathrm{Te}}$ changes the total moment by only $-0.07\,\mu_B$, the moments of the nearest-neighbor Cr atoms increase from $\approx3.11\,\mu_B$ in pristine CST to $3.24–3.25\,\mu_B$ in post-annealed CST by modifying Cr $d$–Te $p$ hybridization; collinear spin densities give a consistent enhancement of $\approx 0.13~\mu_{\text{B}}$ (non-overlapping sphere integration). So, a strong local magnetic reconstruction can exist with an essentially unchanged bulk magnetization.

$\text{Cr}_{i}$ reduces the total moment despite adding a magnetic atom. Spatially resolved spin densities~\cite{SM} reveal that the $\text{Cr}_{i}$ itself is polarized parallel to the host ($\approx +2.8~\mu_{\text{B}}$), whereas the adjacent lattice Cr is only 2.21~\text{\AA} away and carries an opposite moment ($\approx -1.9$ to $-2.0~\mu_{\text{B}}$). This strongly compensated local Cr–Cr configuration is in agreement with short-range antiferromagnetic coupling at short Cr–Cr separation. In the $V_{\mathrm{Te}}$ + $\text{Cr}_{i}$ configuration, the Cr pair (1.64~\text{\AA}) is nearly compensated ($\approx +0.8 / -1.0~\mu_{\text{B}}$) with the full moment loss residing almost entirely on Cr. Each Te in pristine CST carries a magnetic moment of $\approx -0.10~\mu_{\text{B}}$ opposite to Cr, consistent with substantial Cr $d$–Te $p$ hybridization responsible for the ligand-mediated magnetic interaction. The cation vacancies reduce the moment beyond that of any removed ion, consistent with acceptor holes residing in spin-polarized valence states. The results are in good agreement with a consistent framework for magnetic changes upon annealing. A defect population dominated by $V_{\mathrm{Te}}$, as observed by STM [Fig. \ref{fig:STM}], preserves the average moment while enhancing local Cr moments and modifying the Cr–Te ligand field, consistent with the increased  $T_\mathrm{C}$ and $\theta_{\text{CW}}$ [Fig. \ref{MH_MT_all}] and the enhanced uniaxial anisotropy. Cr redistribution within the Te-deficient environment is energetically stabilized and accompanied by the opposite-sign polarization of an adjacent lattice Cr. These locally compensated regions can pin domain walls and enhance coercivity. Consequently, the observed magnetic changes should be viewed as the collective response of a dilute, spatially heterogeneous defect network, rather than as evidence of either a uniform $\text{Cr}^{3+}/\text{Cr}^{2+}$ mixed-valence state or a single double-exchange pathway.

\section{Conclusions}
In conclusion, we present a thorough investigation of vacancy-defect-driven modulation in the magnetic, electrical transport and magnetotransport properties of $\mathrm{Cr_2Si_2Te_6}$ by performing both the experimental and theoretical analyses. From an atomically resolved STM investigation, we demonstrate that the post-annealing induced reconfiguration of the local defect environment characterized by dominant Te vacancies ($\sim$1\%) along with sparse cation-related defects, particularly Cr-associated configurations, serves as a single control parameter for both magnetic order and conduction mechanism in vdW ferromagnetic semiconductors. On the magnetic side, emerging vacancies cause an increase in uniaxial anisotropy by $\approx 50\%$, which quantitatively explains the increased $T_\mathrm{C}$ from $\mathrm{33.5\ K}$ to  $\mathrm{36\ K}$ via the logarithmic anisotropy dependence of 2D order. On the transport side, the reconfigured defect landscape modifies the local electronic environment through altered Cr–Te orbital hybridization, which potentially reduces the transport activation energy from $\sim 189.3$ to $\sim 10.7$ meV and produces a dense set of defect states near $E_{\rm{F}}$ that shifts the low-temperature conduction mechanism to hopping-mediated (2D Mott-VRH) transport, explaining the eight-order-of-magnitude shift (at 6 K) in resistance without complete metallization of the sample. The resulting conducting state enables direct observation of magnetization reversal in magnetotransport. More broadly, we have shown that annealing after growth reconstructs the electrical and magnetic network of CST without altering its long-range crystal symmetry. First-principles calculations suggest that Te-vacancy formation is favorable under a Te-poor environment, which energetically stabilizes the redistributed Cr. The nearly unchanged saturation magnetic moment is consistent with the theoretically predicted non-additive locally increased magnetic response of Te vacancies. Our findings demonstrate that atomic-scale defect engineering via thermal treatment is a straightforward, scalable, and symmetry-preserving approach to tune the magnetism and charge transport in vdW magnetic semiconductors and provide an easy route toward defect-engineered magnetic semiconductors for 2D spintronic applications.

\section*{Acknowledgments}
SS and SK are thankful to the Ministry of Education (MoE), Government of India, for research fellowship support. SS, SK, and PD acknowledge the Department of Physics, Central Research Facility (CRF) and Nano Research Facility (NRF) of the Indian Institute of Technology (IIT) Delhi for fabrication, characterization, and measurement facilities. PD gratefully acknowledges the partial funding support from the Science and Engineering Research Board (SERB) of the Government of India (grant no. SPR/2021/000762), the Indo-French Centre for the Promotion of Advanced Research (IFCPAR/CEFIPRA) through Grant No. 6508-2/2021, and the National Quantum Mission, an initiative of the Department of Science and Technology, Government of India. HCC gratefully acknowledges the Anusandhan National Research Foundation (ANRF), Government of India, for the partial financial support through the National Post-Doctoral Fellowship (N-PDF) (Grant/Sanction No. PDF/2026/005456). We acknowledge Aarti Gautam for XRD measurements and analysis. 

\section*{Data Availability}

The data that support the findings of this article are not publicly available. The data are available from the authors upon reasonable request.

\section*{Experimental and theoretical Details}

\subsection{Synthesis of CST single crystals}
High-quality single crystals of CST were grown by the self-flux method using tellurium as a flux. High-purity elemental Cr (Kurt J. Lesker, 99.999\%), Si (Alfa Aesar, 99.999\%), and Te (Alfa Aesar, 99.999\%) were weighed in a 1:1:9 molar ratio and loaded into a preheated cylindrical alumina crucible inside an argon-filled glovebox ($\mathrm{O_2}\sim 0.1$ ppm, $\mathrm{H_2O}\sim 0.1$ ppm)~\cite{xie2024compositional}. The crucible was then inserted into a quartz tube with preheated quartz wool used as a filter for separating the crystals from the molten Te-flux. The quartz tube was then evacuated to a pressure of $\sim 10^{-3}\,\mathrm{mbar}$  and sealed. The ampoule was placed vertically in a muffle furnace; initially heated to $1100\,^{\circ}\mathrm{C}$ at a rate of $100\,^{\circ}\mathrm{C}\,\mathrm{h}^{-1}$, dwelled for 10 hours, followed by a slow cooling from $1100\,^{\circ}\mathrm{C}$ to $700\,^{\circ}\mathrm{C}$ in 96 hours. At $700\,^{\circ}\mathrm{C}$, the ampoules were inverted and centrifuged at 2500 rpm for 4 minutes to drain excess Te-flux. Shiny, plate-like crystals were collected from the alumina crucible  with a lateral dimensions up to 8 mm and thickness up to 2 mm. The crystals were subjected to post-annealing at $700\,^{\circ}\mathrm{C}$ for 100 h, followed by slow cooling to $500\,^{\circ}\mathrm{C}$ at a rate of $2\,^{\circ}\mathrm{C}\,\mathrm{h}^{-1}$, to relax the growth-induced defects and inhomogeneities in the sample. Owing to the weak vdW interactions between adjacent layers, the as-grown and post-annealed crystals were easily exfoliable.

\subsection{Characterizations}

Compositional analysis and elemental mapping were performed on single crystals using a Scanning Electron Microscope (SEM) (HITACHI, FlexSEM 1000 II) equipped with energy-dispersive X-ray spectroscopy (EDX). Single-crystal XRD data were collected at room temperature using a Bruker D8 Quest diffractometer equipped with a microfocus sealed-tube $\mathrm{Mo}-\mathrm{K_{\alpha}}$ radiation source ($\lambda$ = 0.71073 \r{A}). Data reduction was carried out using the APEX4 software package, and absorption corrections were applied using the multi-scan method implemented in SADABS. The crystal structure of the system was solved by direct methods using SHELXS97 and refined using SHELXL within the OLEX2 interface. The crystallographic orientations of the crystals were determined by $\theta-2\theta$ scan. Phase purity of the grown crystals was further confirmed by performing powder XRD (using an Empyrean Malvern Panalytical X-ray) and Rietveld refinement of the XRD data using the TOPAS software package~\cite{SM}. Raman spectroscopy measurements of the bulk samples were carried out using a Renishaw Raman spectrometer with 532\, nm laser wavelength excitation and $50\times$ optical microscope objective.

For STM measurements, a sample with lateral dimensions of $\mathrm{3\, mm \times 2\,mm}$ and an approximate thickness of $\mathrm{0.5\, mm}$ was used. To get a fresh surface, the crystal was mounted on the STM sample holder with conducting glue and a cylindrical metal post. The sample was cleaved under UHV conditions (pressure $\mathrm{\leq2.7\times 10^{-10}\, mbar}$) at room temperature by hitting the metal post with a wobble stick and immediately transferred to the STM head. All the STM measurements were carried out at liquid nitrogen temperature ($\mathrm{77.2}$ K) with zero magnetic field, using a [Unisoku USM1300 STM with a Nanonis controller] and A mechanically polished Pt-Ir probe. Prior to each measurement, the tip was characterized and the scanner calibrated on an Au(111)/mica reference surface. Obtained STM images were analyzed using MATLAB and WSxM\cite{horcas2007wsxm} software.

The magnetic measurements were performed using a commercial Magnetic Property Measurement System (MPMS-3 SQUID Magnetometer, Quantum Design) with a maximum applied magnetic field ($B$) of $\mathrm{7\, T}$, with $B$ applied parallel and perpendicular to the crystal's c-axis. Electrical transport measurements were carried out using a commercial cryogen-free Physical Property Measurement System (Teslatron, Oxford Instruments, UK) with a maximum magnetic field of $\mathrm{8\, T}$. Four-probe measurements were carried out using a Keithley $\mathrm{2450}$ source meter as the current source and a Keithley $\mathrm{2182A}$ nanovoltmeter for voltage detection. For highly resistive samples, two-probe measurements were performed using a Keithley $\mathrm{6517B}$ electrometer.

\subsection{First principles DFT calculations}

To establish the microscopic mechanisms for the observed experimental phases, first-principles Density Functional Theory (DFT) calculations were performed.  Spin-polarized electronic structure simulations were performed using the Vienna ab initio Simulation Package (VASP) \cite{Kresse1996} within the projector-augmented-wave (PAW) \cite{Blochl1994, kresse1999ultrasoft} formalism, utilizing the Perdew–Burke–Ernzerhof (PBE) generalized-gradient approximation for exchange and correlation \cite{perdew1996generalized}. Full relaxation of atomic positions was conducted prior to calculating the total energies and magnetic moments of the defect structures, from which defect formation and association energetics, electronic band modulations, and spin-polarized projected density of states (PDOS) were extracted.

\bibliography{Ref_manuscript}

\end{document}